\documentclass[a4paper,11pt]{article}
\pdfoutput=1
\usepackage{a4wide}
\usepackage{amsfonts}
\usepackage{amssymb}
\usepackage{amsmath}
\usepackage{dsfont}
\usepackage{graphicx}
\usepackage{multirow}
\usepackage{float}
\usepackage{booktabs}
\usepackage{array}
\usepackage{color}
\usepackage[small,bf]{caption}
\usepackage{subcaption}
\usepackage{cite}
\usepackage{mciteplus}
\usepackage[svgnames]{xcolor}
\usepackage{hyperref} 
\usepackage{appendix}
\usepackage{verbatim}
\usepackage{textcomp}
\usepackage{braket}
\usepackage{bbm}
\usepackage{slashed}
\usepackage{units}

\allowdisplaybreaks
\numberwithin{equation}{section}

\DeclareMathOperator{\tr}{Tr}

\DeclareMathOperator{\ci}{\text{i}}
\DeclareMathOperator{\diff}{\text{d}}

\begin{document}

\begin{titlepage}

\begin{center}
{
\bf\LARGE Regarding the Nature of Neutrinos and\\[0.3em]
Quantum Magic
}
\\[8mm]
Hieu The Pham \footnote{E-mail: \texttt{hieupham@gapp.nthu.edu.tw}}
and 
Martin Spinrath \footnote{E-mail: \texttt{spinrath@phys.nthu.edu.tw}}
\\[1mm]
\end{center}

\vspace*{0.20cm}
{\centering \it
    Department of Physics, National Tsing Hua University,\\ 
    Hsinchu, 300013, Taiwan\\
}
\vspace*{1.20cm}

\begin{abstract}
\noindent
The question if neutrinos are Dirac or Majorana fermions is an open 
issue. Recently, there have been hints that Nature might prefer
parameters which are computationally less complex which can be measured
in terms of a quantity called magic. In this paper we 
discuss the question if the production of Dirac or Majorana neutrinos
in a simplified setup motivated by the early Universe leads to more
magic. For realistic parameters Dirac neutrinos are associated with
much less magic.
\end{abstract}

\end{titlepage}
\setcounter{footnote}{0}

\section{Introduction}

Despite the fact that we know for a long time that neutrinos exist their
properties are still puzzling and a field of active research.
For instance, we still do not know their mass scale or if they
couple to photons.

Another very important question which also makes them unique
among the Standard Model fermions, is the question if they are
Dirac or Majorana fermions. Since they do not have electric charge
unlike all the other known fundamental fermions, they are the only
ones which could be Majorana particles. The most popular way to settle
this question is to look for neutrinoless double beta decay
(for recent overviews, see, for instance,\cite{Cirigliano:2022oqy, Adams:2022jwx}). If this
process would be observed we would know that neutrinos are
Majorana particles \cite{Schechter:1981bd}.
Until experiment settles this issue there is room for speculations
and there has been plenty thereof.

Recently, the particle phenomenology community got interested in concepts
which are more thoroughly discussed in the quantum information community.
For instance, researchers studied entanglement in particle phenomenology in general~\cite{Afik:2025ejh, Afik:2020onf, Robin:2024bdz, Cervera-Lierta:2017tdt, Kanemura:2026won, Subba:2024mnl, ATLAS:2023fsd, Kowalska:2024kbs}, and in neutrino physics in particular~\cite{Balantekin:2023qvm, Blasone:2007vw, Alok:2014gya, Bittencourt:2020lgu, Spagnoli:2025etu, Thaler:2024anb,Razzaghi:2026xyz}.
Furthermore, colleagues  discussed
the question how much magic is associated to 
scattering processes~\cite{Li:2026zum, Liu:2025frx, Chernyshev:2024pqy, Liu:2025qfl, White:2024nuc, Liu:2025bgw, Shen:2026lsn, Cao:2026aye, Aoude:2025jzc, Liu:2026gju, Chen:2026uve, Gargalionis:2025iqs, Viaux:2026skf}. Quantum magic, or in short magic, is a measure for
quantum computational complexity and interestingly
in~\cite{Liu:2025bgw} it was  shown that the value of the weak
mixing angle is astonishingly close to a minimum of magic.
Inspired by this study we want to ask if Dirac or Majorana neutrino
production has less magic. In the early universe
when the neutrinos decoupled from the thermal bath at a temperature
of about 1~MeV a lot of neutrinos were produced. So if
nature does indeed want to minimize computational complexity,
magic, that could give a hint if neutrinos are Dirac or Majorana 
particles.

The rest of the paper is organized as follows:
In Sec.~\ref{sec:Magic} we give a brief introduction to
what magic is and explain the calculations we perform.
Then in Sec.~\ref{sec:Comparison} we discuss our results
and, in particular, show how the magic depends on the
energy of the production process and the involved fermion masses.
Finally, we summarize and draw
some conclusions in 
Sec.~\ref{sec:Summary}. We also provide two appendices with 
additional details.

\section{Qauntum Magic for Particle Phenomenologists}
\label{sec:Magic}

Magic is a concept which was introduced in quantum information theory
to measure the quantum computational complexity of a state~\cite{Bravyi:2004isx}. Simply
speaking it was shown that to simulate a stabilizer (quantum) state 
it takes only polynomial time to simulate on a classical computer
while for a magic
(non-stabilizer) state the computational time would grow exponentially, 
for details, see the Gottesman--Knill theorem~\cite{Gottesman:1998hu}.
Therefore magic states are special and as we mentioned in the introduction
there have been speculations that nature might prefer to reduce the magic \cite{Liu:2025bgw, Liu:2026gju}.

Here, we now want to briefly summarize how to calculate the magic
of a system.
For a single qubit, the Pauli group is defined as \cite{Nielsen:2012yss}
\begin{equation}
	G_1 \equiv \{\pm I,\pm \ci I, \pm X,\pm \ci X, \pm Y,\pm \ci Y,\pm Z,\pm \ci Z\},
\end{equation}
which includes the Pauli matrices and the multiplicative factors $\pm1,\pm \ci$. The $X$, $Y$, $Z$ here are the Pauli matrices
\begin{equation}
	I = \begin{pmatrix}
		1 & 0 \\
        0 & 1
	 \end{pmatrix},\quad
	X =\begin{pmatrix}
		0 & 1 \\
        1 & 0
	\end{pmatrix},\quad 
	Y =\begin{pmatrix}
		0 & -\ci\\
        \ci & 0
	\end{pmatrix},\quad
	Z =\begin{pmatrix}
		1 & 0\\
        0 & -1
	\end{pmatrix}.
\end{equation}
This can also be generalized to $n$-qubits where the Pauli group is 
definded as
\begin{equation}
	G_n = \{ \phi P_1 \otimes P_2 \otimes \dots \otimes P_n \mid P_i \in \{I, X, Y, Z\}, \phi \in \{\pm 1, \pm \ci\} \}.
\end{equation}
$G_n$ has $4^{n+1}$ elements.

A stabilizer state $\psi_S$ is defined as~\cite{Liu:2025qfl}
\begin{equation}\label{eq:stabilizerstate}
	g \ket{\psi_S}=\ket{\psi_S},\quad g\in G_n.
\end{equation}
So a stabilizer state is an eigenstate of some element of $G_n$
with eigenvalue $+1$.
The set of these elements is a subgroup of 
$G_n$ called the stabilizer group $S_n$. 
The stabilizer group for $n$-qubits has $2^n$ elements with
$n$ generators.

It can be shown that the number of $n$-qubit pure\footnote{
We only consider pure stabilizer states here. For a discussion
of mixed states, see, for instance, \cite{Leone:2021rzd, White:2024nuc}.
} stabilizer states 
is~\cite{Aaronson:2004xuh}
\begin{equation}
    \label{eq:N}
	N =  2^n\prod_{k=0}^{n-1}(2^{n-k}+1).
\end{equation}
Then, for example, with $n=1$, we have six stabilizer states (which are the eigenstates of $X$, $Y$, $Z$) and 60 stabilizer states for $n=2$.
We call the set of stabilizer states $\sigma_n$.

One essential requirement to quantify non-stabilizerness, the magic,
of pure states,
is faithfulness. That means that the measure we use must be zero for
a stabilizer state. 
The stabilizer R\'enyi entropy (SRE)~\cite{Leone:2021rzd} of order
$\alpha$ is widely adopted for this purpose.

To introduce the SRE we begin from the squared expectation value of
an operator $P \in G_n$ for a pure state $\ket{\psi}$,
\begin{equation}\label{eq:xi}
	\Xi_P(\ket{\psi}) 
    \equiv \sum_{P\in G_n} \frac{1}{d} \braket{\psi|P|\psi}^2 
    = \sum_{P\in G_n} \frac{1}{d} \tr(\rho P)
    \equiv \sum_{P\in G_n}\xi_P(\ket{\psi}) \;,
\end{equation}
with $d=2^n$ and we introduced the density matrix
$\rho \equiv \ket{\psi}\bra{\psi}$ here.
Note that \cite{Leone:2021rzd}
\begin{align}
    \sum_{P\in G_n}\xi_P(\ket{\psi})=(\tr\ket{\psi}\bra{\psi})^2=1 \text{ and } \Xi_P(\ket{\psi}) \ge 0 \;.
\end{align}
The stabilizer $\alpha$-R\'enyi entropy (SRE$\alpha$) is then defined as
\begin{equation}
    \label{eq:SREalpha}
	M_\alpha(\ket{\psi}) \equiv \frac{1}{1-\alpha}  \log \Xi_P^\alpha(\ket{\psi}) - \log d \;.
\end{equation}
It has the properties~\cite{Leone:2021rzd,Liu:2025qfl}:
\begin{itemize}
	\item For a stabilizer state $\ket{\psi}$, $\Xi_P(\ket{\psi})=\pm1$. So that in that case for $d = 2^n$ 
    $M_\alpha$ vanishes. 

    \item For a magic state, $M_\alpha>0$.
    
	\item For a unitary Clifford operation 
    $\ket{\psi}\to C\ket{\psi}$. The SRE$\alpha$ is stable, or $M_\alpha(\ket{\psi})= M_\alpha(C\ket{\psi})$.
	
	\item Additivity for product states: ($M_\alpha(\ket{\psi} \otimes \ket{\phi}) = M_\alpha(\ket{\psi}) + M_\alpha(\ket{\phi})$).

\end{itemize}

Compared to other R\'enyi orders, the stabilizer 2-R\'enyi entropy 
($M_2$) offers clear experimental advantages. Built upon the expectation
values of Pauli strings, $M_2$ can be directly measured via local 
randomized measurements without requiring full quantum state tomography.
In contrast, other R\'enyi orders typically involve more complex 
mathematical structures. Furthermore, $M_2$ also exhibits specific 
theoretical advantages; for more details, see, for instance
Refs.~\cite{Elben:2019dxb,Brydges:2019wut,Leone:2021rzd,Oliviero:2022bqm,Haug:2023ffp}. Hence,
in the following, we will use $M_2$ and when we refer to SRE we refer
to the stabilizer 2-R\'enyi entropy specifically.

Here in this paper we want to study the amount of magic generated through neutrino 
production from electron-positron annihilation,
i.e., $e^+ e^- \to \bar{\nu} \nu$ for Dirac neutrinos
and  $e^+ e^- \to \nu \nu$ for Majorana neutrinos. To do this
we follow closely the setup as described in 
\cite{Liu:2025qfl}. Both, initial and final state,
consist of two spin $1/2$ fermions so we will consider processes
like, for example,
$\ket{\uparrow \downarrow} \to \ket{\uparrow \downarrow}$.
We will call this $\ket{i} \to \ket{f}$
in general.
Here we need to choose a basis and we will come back to
this issue later.

We have calculated the scattering matrix elements 
$\mathcal{M}$
for all 16 combinations of initial and final state spin configurations.
So we can write $\mathcal{M}$ as a $4 \times 4$ matrix in this space.
We want to calculate the quantity
\begin{equation}
	\Xi_2 = \sum_{P \in G_2} \frac{ \braket{f| P |f}^4}{4} \;,
\end{equation}
in terms of ingoing stabilizer states. Then using the replacement
\begin{align}
    \label{eq:Def_f_from_i}
    \ket{f} = \frac{\mathcal{M}_{fi}}{\sqrt{\sum_k \bra{i} \mathcal{M}^*_{ik} \mathcal{M}_{ki} \ket{i} }} \ket{i} \;,
\end{align}
we find
\begin{equation}
    \label{eq:xiin}
	\Xi_2 
    = \frac{1}{4} \sum_{P \in G_2}  \left[ \frac{ \sum_{f,f'}  \braket{i|\mathcal{M}_{if'}^*  P_{f' \, f} \mathcal{M}_{fi} |i}}{  \sum_f \braket{i|\mathcal{M}_{if}^* \mathcal{M}_{fi} |i}} \right]^4 \;.
\end{equation}
Note that the elements of the Pauli group $P$ are also $4 \times 4$
matrices in the same space of spin states in which we define the
matrices $\mathcal{M}_{fi}$.
Furthermore, note that there are in fact 60 different $\Xi_2$ to calculate, one for each
$\ket{i} \in \sigma_2$. Each $\Xi_2$ can depend on the parameters
of the theory and kinematic quantities like energies, momenta and scattering
angles.
For an explicit list of the 60 stabilizer states, please check 
Tab.~\ref{tab:stabilizerstate} in App.~\ref{app:stabilizerstate} taken from
\cite{Liu:2025qfl}.
Once we have calculated $\Xi_2$
we can easily calculate the SRE via 
eq.~\eqref{eq:SREalpha} setting $\alpha =2$ and $d = 2$.

One choice which affects the results is actually the choice of the spin basis.
When talking about scattering one often considers the center of momentum
frame and the momenta of the incoming particles are put along the
$z$-axis. The outgoing momenta are then given by the scattering
angle $\theta$ with respect to the $z$-axis. In this paper the
spin-orientation is particularly important and there one can make
different choices. The basis which is most intuitive for particle physicists
is the ``helicity basis", see also the discussion in \cite{Li:2026zum},
for which we will show results here.
In this basis, each particle's spin is projected along its own momentum
direction. 

In fact, the magic value depends on the choice of basis. For instance,
if we would choose a basis where the spin-direction of the 
outgoing particles is defined along the $z$-axis we would get a quantitatively different
result. We have to keep in mind here that magic is not an observable but
a measure for quantum computational complexity. Such measures are invariant under Clifford 
transformations, but local unitary rotations are non-Clifford operators.
In the literature, indeed
different bases and approaches have been discussed to reduce the basis
dependency, see, for instance, \cite{Cao:2024nrx, Qian:2025oit, Robin:2025dgw, Chu:2026yxm, Cao:2023mzo}.
Nevertheless, from our results it will become apparent why
for realistic fermion masses we expect Dirac neutrino production
to have less magic compared to Majorana neutrino production independent
of the basis.

Furthermore, apart from showing results for the helicity basis we also show results
using a measure that isolates and 
removes the local magic contributed by single-qubit unitary basis 
transformations. That is the so-called non-local magic 
defined as~\cite{Qian:2025oit}
\begin{equation}
	M_2^{\text{NL}}(\ket{f}) = \min_{U_A, U_B \, \in \, SU(2)} M_2\big((U_A \otimes U_B)\ket{f}\big) \;,
\end{equation}
where $U_A$ and $U_B$ are rotations in the spin basis of the two
particles.
By minimizing over the local rotations of each individual qubit,
one isolates the intrinsic magic that cannot be eliminated by
any local unitary operation. In that sense, it eliminates the basis
dependence.

A pure two-qubit state expressed in its Schmidt decomposition
locally realizes its non-local magic. This in turn provides a 
direct interpretation of non-local magic in terms of the 
entanglement spectrum, showing that this minimized value 
is determined entirely by the state's bipartite entanglement 
and can be expressed via the reduced density matrix $\rho_A$ (or $\rho_B$)~\cite{Busoni:2026lvp,Gargalionis:2026onv}
\begin{equation}
	M_2^{\text{NL}}(\ket{\psi}) = -\log \left(1 - \chi^2 + \chi^4\right) \;,
\end{equation}
where the concurrence $\chi$ is given by
\begin{equation}
	\chi = \sqrt{2\left(1 - \tr(\rho_A^2)\right)} = \sqrt{2\left(1 - \tr(\rho_B^2)\right)} \;.
\end{equation}
From these relations, the non-local magic can be analytically computed.

In practical calculations, while evaluating $\chi$ may nominally rely 
on a specific reference basis, every basis choice yields identical
non-local magic results.
To calculate $\chi$ symbolically, let us consider a general 
two-qubit pure state written in the standard computational basis
\begin{equation}
	\ket{\psi}=c_1\ket{\uparrow\uparrow}+c_2\ket{\uparrow\downarrow}+c_3\ket{\downarrow\uparrow}+c_4\ket{\downarrow\downarrow} \;.
\end{equation}
The normalization factor $N$ of this state is
\begin{equation}
	N=\braket{\psi|\psi}=|c_1|^2+|c_2|^2+|c_3|^2+|c_4|^2 \;.
\end{equation}
The density operator of the normalized pure state is 
\begin{equation}
	\rho=\frac{1}{N}\ket{\psi}\bra{\psi} \;,
\end{equation}
or in matrix form after tracing out one qubit
\begin{equation}
	\rho_A = \frac{1}{N} \begin{pmatrix} |c_1|^2 + |c_2|^2 & c_1 c_3^* + c_2 c_4^* \\ c_1^* c_3 + c_2^* c_4 & |c_3|^2 + |c_4|^2 \end{pmatrix}.
\end{equation}
From the definition of $\chi$ we finally get
\begin{equation}
	\chi^2 = \frac{4 |c_1 c_4 - c_2 c_3|^2}{N^2} \;.
\end{equation}

The above statements were general so let us rewrite this now for the
case of scattering in a more explicit form. We take $\ket{\psi}$
to be the final state and define an initial state using a computational
basis
\begin{align}
    \ket{f} &= c_1\ket{\uparrow\uparrow}+c_2\ket{\uparrow\downarrow}+c_3\ket{\downarrow\uparrow}+c_4\ket{\downarrow\downarrow} \;, \\
    \ket{i} &= a_1\ket{\uparrow\uparrow}+a_2\ket{\uparrow\downarrow}+a_3\ket{\downarrow\uparrow}+a_4\ket{\downarrow\downarrow} \;.
\end{align}
The relationship between the $a_i$ and $c_i$ coefficients is given
by the scattering matrix
\begin{equation}
    c_i = \dfrac1{N}\sum_j \mathcal{M}_{ij} \, a_j \;,
\end{equation}
where here the normalization factor $N^2=\sum_{k,l}|\mathcal{M}_{kl}a_l|^2$.

Again, for each initial stabilizer state fixing the coefficients $a_i$
we calculate a non-local magic.

\section{Comparing Quantum Magic for Dirac and Majorana Neutrino Production}
\label{sec:Comparison}

We begin our discussion with the scattering matrices $\cal{M}$ in the helicity basis
with the ordering 
$\{ \ket{\uparrow\uparrow} , \ket{\uparrow\downarrow}, \ket{\downarrow\uparrow}, \ket{\downarrow\downarrow} \}$
and where the arrow refers to positive or negative helicity.
To simplify notation we introduce the following kinematic parameters and dimensionless ratios:
\begin{align}
	\lambda_e &= \frac{m_e}{E_0} \;, & \lambda_\nu &= \frac{m_\nu}{E_0} \;, \\
	\beta_e &= \sqrt{1 - \lambda_e^2} \;, &
	\beta_\nu &= \sqrt{1 - \lambda_\nu^2} \;, \\
    \beta_e^{\pm} &= 1 \pm \beta_e \;, &
	\beta_\nu^{\pm} &= 1 \pm \sqrt{1 - \lambda_\nu^2} \;,
\end{align}
where $m_e = 511$~keV is the electron mass, $m_\nu$ the neutrino mass (we will use $0.1$~eV as a benchmark point) and $E_0$
is the center-of-momentum energy of the incoming
electron. Later we will also use $m_H = 125$~GeV for the Higgs mass and
$g_V^\ell=4 \, s_W^2-1$ with the weak mixing angle 
$s_W^2 = 0.231$~\cite{ParticleDataGroup:2026mpi}.

We assume here a Yukawa interaction $y_\nu$ of the neutrinos with the Higgs boson
for both Dirac and Majorana neutrinos,
\begin{equation}
	y_{\nu}=\dfrac{\sqrt{2} \, m_\nu}{v} \;,
\end{equation}
with $v \approx 246$~GeV the Higgs vacuum expectation value and there
is also an analogous electron Yukawa coupling, $y_e$.
For Dirac neutrinos that is just the standard Higgs mechanism to give
fermion masses. For Majorana neutrinos we use the 
standard Weinberg operator~\cite{Weinberg:1979sa}
which also induces a Yukawa coupling after setting one of the
Higgs fields on its vev.

The scattering matrix elements for Dirac and Majorana neutrinos
are then different. Let us begin with the Dirac case,
where we can write
\begin{align}
    {\cal M}_{D} =\sqrt{2} \, E_0^2 \, G_F( D_W + D_Z + D_H) \;.
\end{align}
The three matrices $D_W$, $D_Z$ and $D_H$ 
correspond to the exchange of a $W$-, $Z$- and $H$-boson
respectively. But we want to point out here that we are working
in the low energy theory, where we treat the interactions as
effective four-fermion operators.

The explicit form of the matrices
in the helicity basis are  
\begin{align}
    D_W &= \begin{pmatrix}
		-4 \lambda_e \lambda_\nu s_{\theta/2}^2 & 2 \lambda_\nu \beta_e^- s_\theta & 2 \lambda_\nu\beta_e^+ s_\theta & -4 \lambda_e \lambda_\nu c_{\theta/2}^2 \\[5pt]
		-2 \beta_\nu^- \lambda_e s_\theta & 4 \beta_\nu^- \beta_e^- c_{\theta/2}^2 & -4 \beta_\nu^- \beta_e^+ s_{\theta/2}^2 & 2 \beta_\nu^- \lambda_e s_\theta \\[5pt]
		-2 \beta_\nu^+ \lambda_e s_\theta & -4 \beta_\nu^+ \beta_e^- s_{\theta/2}^2 & 4 \beta_\nu^+ \beta_e^+ c_{\theta/2}^2 & 2 \beta_\nu^+ \lambda_e s_\theta \\[5pt]
		-4 \lambda_e \lambda_\nu c_{\theta/2}^2 & -2 \lambda_\nu \beta_e^- s_\theta & -2 \lambda_\nu\beta_e^+ s_\theta & -4 \lambda_e \lambda_\nu s_{\theta/2}^2
	\end{pmatrix}\;,\\
    D_Z &= \begin{pmatrix}
		-\lambda_e \lambda_\nu \big(g_V^\ell c_\theta + 1\big) & -\lambda_\nu (\beta_e + g_V^\ell) s_\theta & -\lambda_\nu(g_V^\ell - \beta_e) s_\theta & \lambda_e \lambda_\nu \big(g_V^\ell c_\theta - 1\big) \\[5pt]
		\beta_\nu^- \lambda_e g_V^\ell s_\theta & -2 \beta_\nu^- (\beta_e + g_V^\ell) c_{\theta/2}^2 & 2 \beta_\nu^- (g_V^\ell - \beta_e) s_{\theta/2}^2 & -\beta_\nu^- \lambda_e g_V^\ell s_\theta \\[5pt]
		\beta_\nu^+ \lambda_e g_V^\ell s_\theta & 2 \beta_\nu^+ (\beta_e + g_V^\ell) s_{\theta/2}^2 & -2 \beta_\nu^+ (g_V^\ell - \beta_e) c_{\theta/2}^2 & -\beta_\nu^+ \lambda_e g_V^\ell s_\theta \\[5pt]
		\lambda_e \lambda_\nu \big(g_V^\ell c_\theta - 1\big) & \lambda_\nu (\beta_e + g_V^\ell) s_\theta & \lambda_\nu(g_V^\ell - \beta_e) s_\theta & -\lambda_e \lambda_\nu \big(g_V^\ell c_\theta + 1\big)
	\end{pmatrix}\;,\\
    D_H &= \frac{4 \beta_e \beta_\nu \lambda_e \lambda_\nu E_0^2}{m_H^2} \begin{pmatrix}
		1 & 0 & 0 & -1 \\
		0 & 0 & 0 & 0 \\
		0 & 0 & 0 & 0 \\
		-1 & 0 & 0 & 1
	\end{pmatrix}\;,
\end{align}
where we introduced the abbreviations
$s_\theta = \sin \theta$, $c_\theta = \cos \theta$,
$s_{\theta/2}^2 =  \sin^2 (\theta/2)$, $c_{\theta/2}^2 =  \cos^2 (\theta/2)$
and $\theta$ is the scattering angle.

For Majorana neutrinos we write in a similar fashion
\begin{align}
    {\cal M}_{M} = \sqrt{2} \, E_0^2 \, G_F(M_W + M_Z + M_H) \;,
\end{align}
with the explicit forms 
\begin{align}
    M_W &= \begin{pmatrix}
		-4 \lambda_e \lambda_\nu & 0 & 0 & -4 \lambda_e \lambda_\nu \\[5pt]
		4 \beta_\nu \lambda_e s_\theta & -8 \beta_\nu \beta_e^- c_{\theta/2}^2 & 8 \beta_\nu \beta_e^+ s_{\theta/2}^2 & -4 \beta_\nu \lambda_e s_\theta \\[5pt]
		-4 \beta_\nu \lambda_e s_\theta & -8 \beta_\nu \beta_e^- s_{\theta/2}^2 & 8 \beta_\nu \beta_e^+ c_{\theta/2}^2 & 4 \beta_\nu \lambda_e s_\theta \\[5pt]
		-4 \lambda_e \lambda_\nu & 0 & 0 & -4 \lambda_e \lambda_\nu
	\end{pmatrix}\;,\\
    M_Z &= \begin{pmatrix}
		-2 \lambda_e \lambda_\nu & 0 & 0 & -2 \lambda_e \lambda_\nu \\[5pt]
		-2 \beta_\nu \lambda_e g_V^\ell s_\theta & 4 \beta_\nu (\beta_e + g_V^\ell) c_{\theta/2}^2 & 4 \beta_\nu (\beta_e - g_V^\ell) s_{\theta/2}^2 & 2 \beta_\nu \lambda_e g_V^\ell s_\theta \\[5pt]
		2 \beta_\nu \lambda_e g_V^\ell s_\theta & 4 \beta_\nu (\beta_e + g_V^\ell) s_{\theta/2}^2 & 4 \beta_\nu (\beta_e - g_V^\ell) c_{\theta/2}^2 & -2 \beta_\nu \lambda_e g_V^\ell s_\theta \\[5pt]
		-2 \lambda_e \lambda_\nu & 0 & 0 & -2 \lambda_e \lambda_\nu
	\end{pmatrix}\;,\\
    M_H &= \frac{8 \beta_\nu \beta_e \lambda_e \lambda_\nu E_0^2}{m_H^2} \begin{pmatrix}
		1 & 0 & 0 & -1 \\
		0 & 0 & 0 & 0 \\
		0 & 0 & 0 & 0 \\
		-1 & 0 & 0 & 1
	\end{pmatrix}\;.
\end{align}

Note that in both cases the $W$-channel only contributes if the final
state neutrino is an electron neutrino. For muon and tau neutrinos
this part is set to zero. We discuss both cases below. In this
study we also neglect flavor mixing. According to our understanding the most proper
way to discuss this would be to consider a six-dimensional Hilbert space 
($\mathcal{H}_s(2)\otimes\mathcal{H}_f(3)$, two-dimensional spin space times
three-dimensional flavor space) for each of the final state
fermions. So the final state would be from a 36-dimensional Hilbert space
which significantly complicates the discussion and we leave this for a
future work. But from
our results for this simple scenario we do not expect any qualitative
changes when considering the full neutrino mixing.

Using the above scattering amplitudes we see that the
quantum magic depends
on $E_0$, the scattering angle $\theta$,
the fermion masses, $s_W$ and the Higgs boson mass.
The dependence on $G_F$ cancels out by the normalization. This is true only in the low energy
approximation on which we focus here.

In principle, all stabilizer states can contribute and
all scattering angles can appear so we will follow the approach in 
\cite{Liu:2025qfl}, average over the 
60 initial states and average 
over $\theta$ (the whole solid angle actually) to get the total magic,
\begin{align}
    M_\text{tot} &= \frac{1}{2} \int \diff \cos \theta \, \frac{1}{60 }\sum_{\ket{i} \in \sigma_2} M_2(\ket{i}, \theta) \;, \\
    M_\text{tot}^{\text{NL}} &= \frac{1}{2}  \int \diff \cos \theta \, \frac{1}{60 }\sum_{\ket{i} \in \sigma_2} M_2^\text{NL}(\ket{i},\theta) \;.
\end{align}

\begin{figure}
    \centering
    \includegraphics[width=0.48\linewidth]{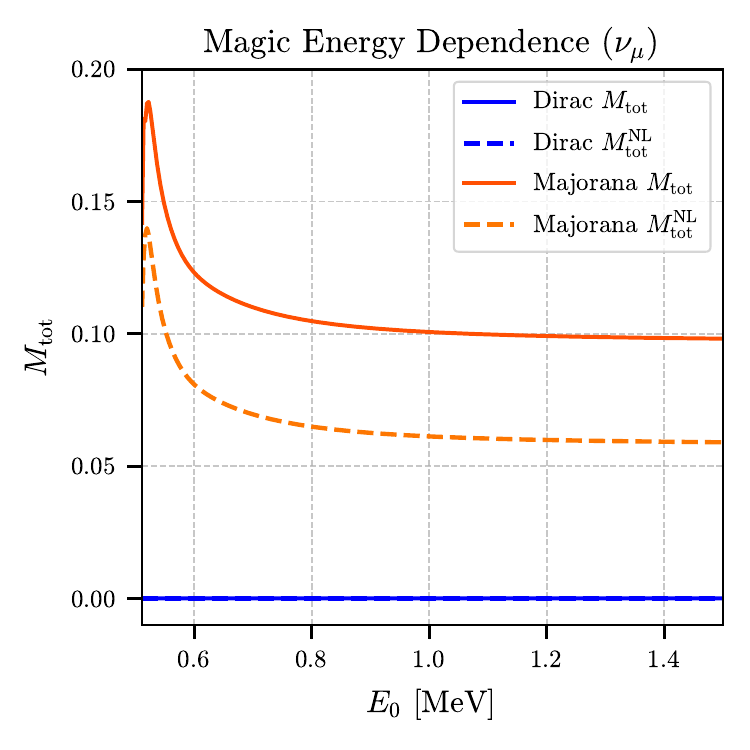} 
    \hfill
    \includegraphics[width=0.48\linewidth]{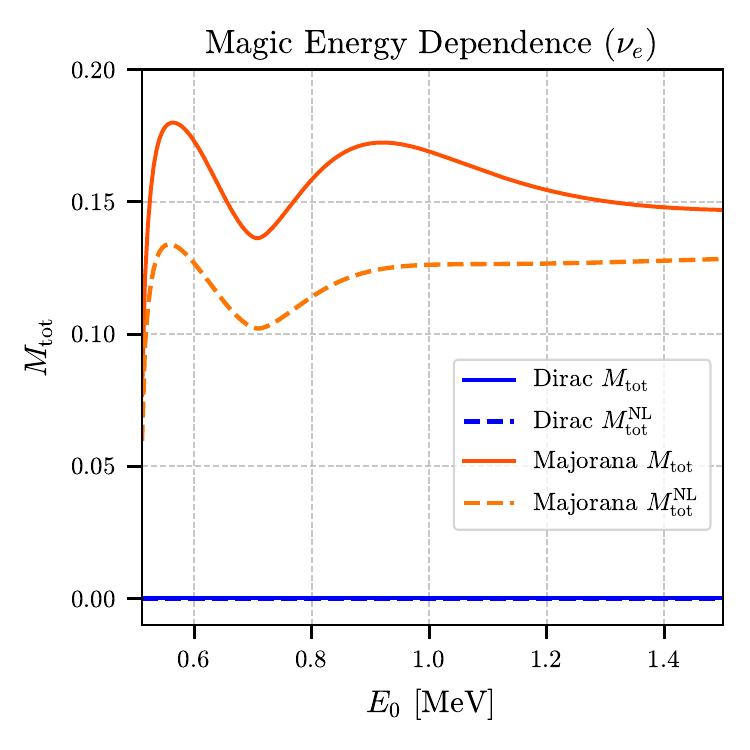}
    \caption{The magic generated through the neutrino production processes for Dirac and Majorana neutrino cases, with the $m_e=511$~keV and neutrino mass $m_\nu = 0.1$~eV. The left for $e^-e^+\to\nu_\mu\bar{\nu}_\mu/\nu_\mu\nu_\mu$ process and right for $e^-e^+\to\nu_e\bar{\nu}_e/\nu_e\nu_e$. The orange solid line (light orange dashed line) is SRE $M_\text{tot}$ (non-local magic $M_\text{tot}^\text{NL}$) for the Majorana neutrino case. The Dirac cases are the two blue lines (straight and dashed) which almost perfectly overlap.
    For the muon neutrinos the Majorana magic has its
    maximum at about 0.52~MeV.  
    For the electron neutrinos the Majorana magic has its
    maximum at about 0.56~MeV. The Dirac magic has a non-zero
    maximum of $\mathcal{O}(10^{-7})$ in both cases.
    }
    \label{fig:E0_Dependence}
\end{figure}

In Fig.~\ref{fig:E0_Dependence} we show the dependence of the total magic
in the helicity basis and the total non-local magic as a function of the
center-of-momentum energy $E_0$ for muon and electron neutrinos in the final
state. In this figure we fixed $m_\nu = 0.1$~eV. It is obvious that for both
neutrino flavors Dirac neutrino production has far less magic than
Majorana neutrino production. The maximal magic is similar in both cases but
for the electron neutrinos there is another local minimum for Majorana
neutrinos at about $0.7$~MeV.
In both cases, magic converges to finite values in the limit $E_0 \to m_e$.

For the Dirac case we find very small (but non-zero) numbers. Sending all
masses to zero the magic would actually become exactly zero. We can
understand this from the scattering amplitudes which in the massless limit
become
\begin{align}
    D_W &= \begin{pmatrix}
		0 & 0 & 0 & 0 \\[5pt]
		0 & 0 & 0 & 0 \\[5pt]
		0 & 0 & 16 \, c_{\theta/2}^2 & 0 \\[5pt]
		0 & 0 & 0 & 0
	\end{pmatrix}\;,\\
    D_Z &= \begin{pmatrix}
		0 & 0 & 0 & 0 \\[5pt]
		0 & 0 & 0 & 0 \\[5pt]
		0 & 4 (1 + g_V^\ell) s_{\theta/2}^2 &  4 (1- g_V^\ell) c_{\theta/2}^2 & 0 \\[5pt]
		0 & 0 & 0 & 0
	\end{pmatrix}\;,\\
    D_H &= 0\;.
\end{align}
And then we see that the only non-zero scattering states are proportional
to stabilizer state \#4 from Tab.~\ref{tab:stabilizerstate}. And hence,
there is no magic.

We can also understand this in terms of physics. In the massless limit
the states are chiral and weak interactions can couple only to left-chiral
particles (and right-chiral anti-particles). As a consequence there is only
one final state possible which is also a stabilizer state.

For the Majorana neutrinos things are different though. In the massless
limit we find
\begin{align}
    M_W &= \begin{pmatrix}
		0 & 0 & 0 & 0 \\[5pt]
		0 & 0 & 16 \, s_{\theta/2}^2 & 0 \\[5pt]
		0 & 0 & 16 \, c_{\theta/2}^2 & 0 \\[5pt]
		0 & 0 & 0 & 0
	\end{pmatrix}\;,\\
    M_Z &= \begin{pmatrix}
		0 & 0 & 0 & 0 \\[5pt]
		0 & 4 (1 + g_V^\ell) c_{\theta/2}^2 & 4 (1 - g_V^\ell) s_{\theta/2}^2 & 0 \\[5pt]
		0 & 4 (1 + g_V^\ell) s_{\theta/2}^2 & 4 (1 - g_V^\ell) c_{\theta/2}^2 & 0 \\[5pt]
		0 & 0 & 0 & 0
	\end{pmatrix}\;,\\
    M_H &= 0 \;.
\end{align}
Here the final state is only 
a stabilizer state for particular values of $\theta$ and in general Majorana neutrino production
involves magic.

We can also understand this in terms of physics. For two Majorana neutrinos
of the same flavor in the final state, the final-state wavefunction is 
anti-symmetric. The two neutrinos in the final state are entangled in that
sense.
This has consequences for the matrix elements even in
the massless limit as
was pointed out already in \cite{Srivastava:1997fy}. But we want to 
emphasize that this is not in contradiction with the practical Dirac-Majorana
confusion theorem \cite{Kayser:1982br} since here we are not talking about
observables.

\begin{figure}
    \centering
    \includegraphics[width=0.7\linewidth]{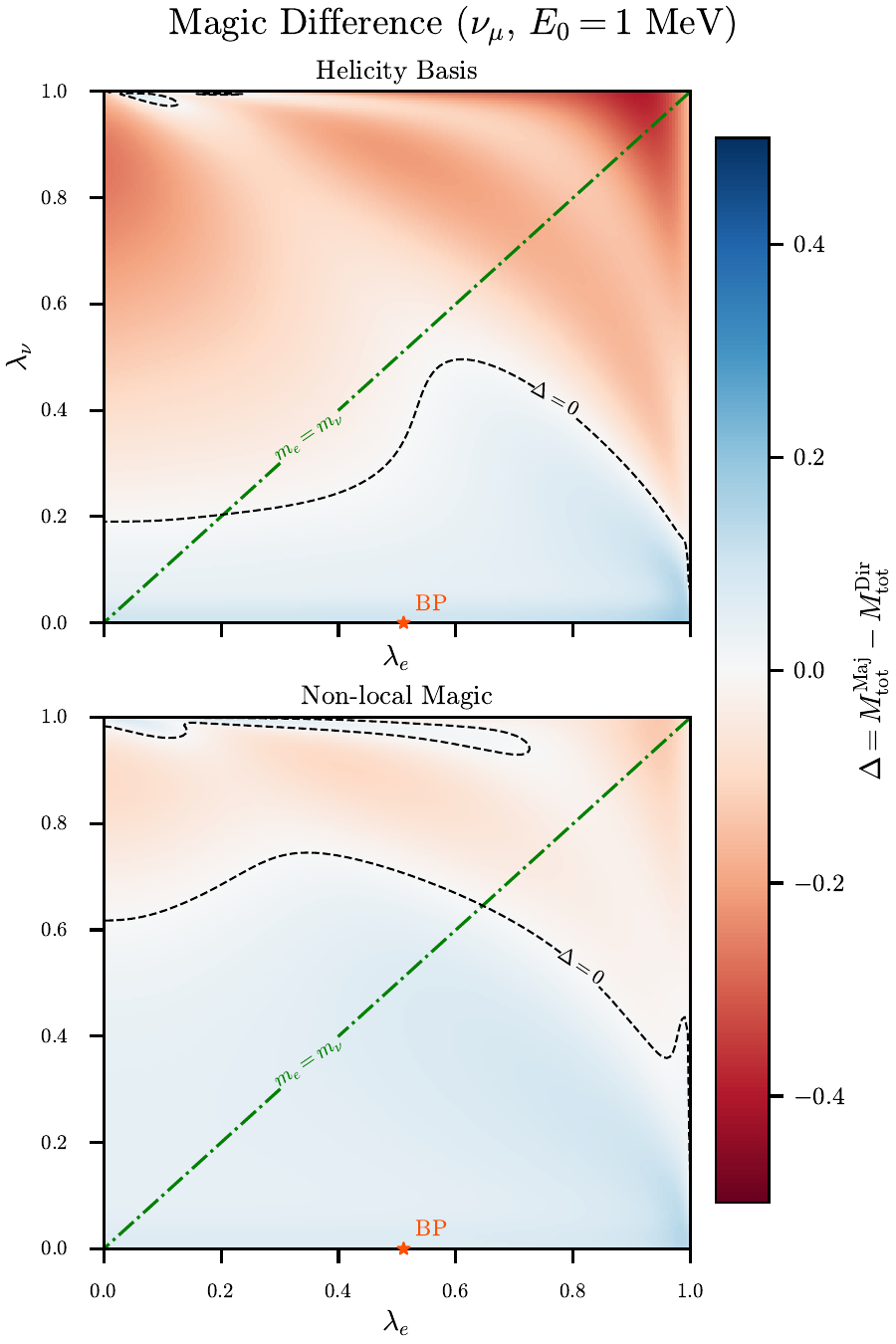} 
    \caption{
    Difference of the total magic for muon Dirac and Majorana neutrinos
    in the final state as a function of the fermion masses in relation
    to the center of mass energy (here $E_0 = 1$~MeV).
    In the top row we show the magic in the helicity basis and 
    in the bottom row non-local magic.
    In the red-shaded regions Dirac
    neutrinos would be associated to more magic while in the blue regions
    Majorana neutrinos have more magic. The border between the two regions,
    where $\Delta M = 0$ is shown as a dashed line. We highlight our benchmark point (BP)
    $m_\nu = 0.1$~eV, $m_e = 511$~keV with an orange star
     which is in the blue region with $\Delta > 0$.
    }
    \label{fig:Mass_Depence_Diff_mu}
\end{figure}

\begin{figure}
    \centering
    \includegraphics[width=0.7\linewidth]{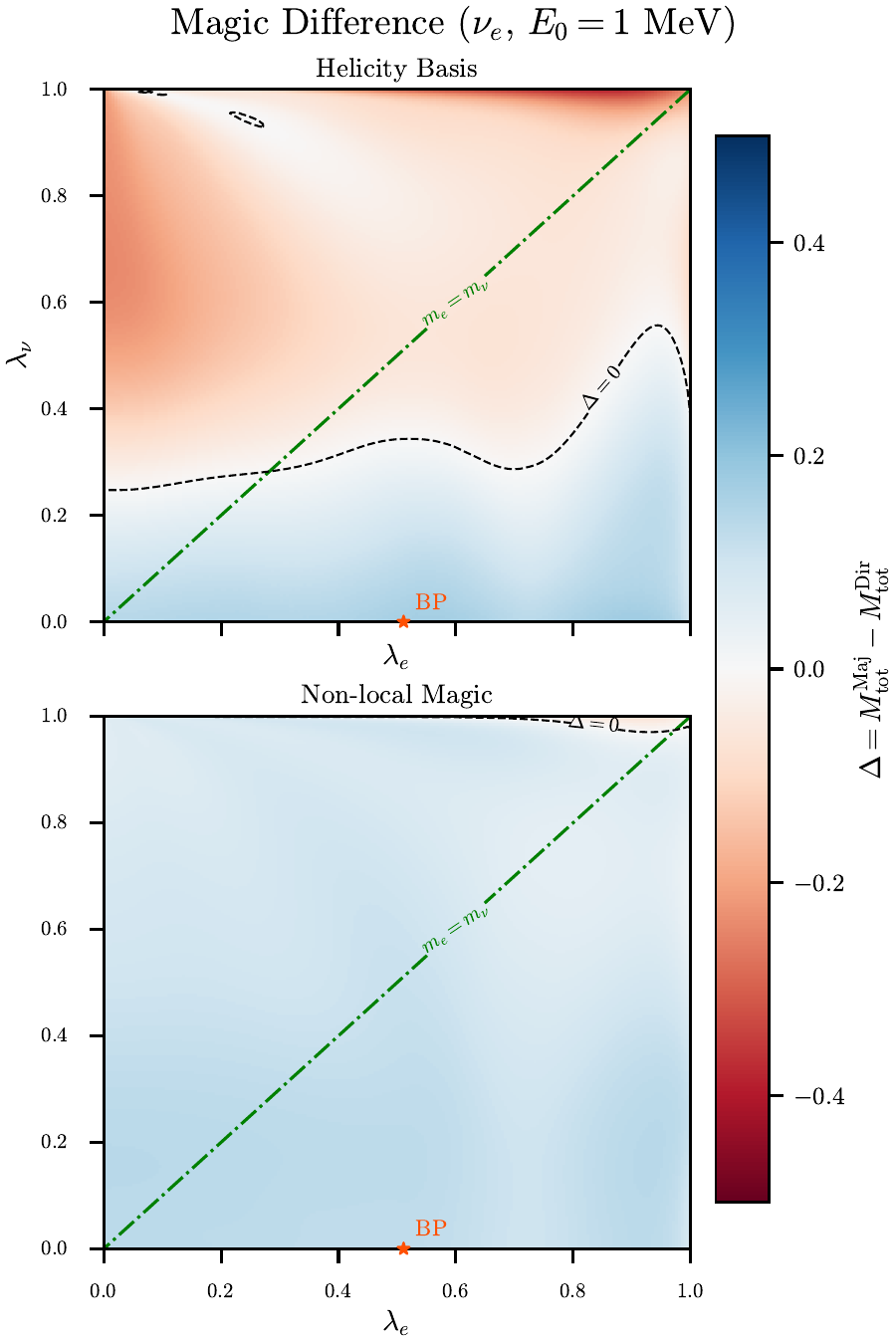} 
    \caption{
    Difference of the total magic for electron Dirac and Majorana neutrinos
    in the final state as a function of the fermion masses in relation
    to the center of mass energy (here $E_0 = 1$~MeV).
    In the top row we show the magic in the helicity basis and 
    in the bottom row non-local magic.
    In the red-shaded regions Dirac
    neutrinos would be associated to more magic while in the blue regions
    Majorana neutrinos have more magic. The border between the two regions,
    where $\Delta M = 0$ is shown as a dashed line. We highlight our benchmark point (BP)
    $m_\nu = 0.1$~eV, $m_e = 511$~keV with an orange star
     which is in the blue region with $\Delta > 0$.
    }
    \label{fig:Mass_Depence_Diff_e}
\end{figure}

Now one might wonder, if for heavy fermion masses that changes.
Remember that,
our argument that the magic is small for Dirac neutrinos is based on the
smallness of the fermion masses, in particular,
So in Figs.~\ref{fig:Mass_Depence_Diff_mu} and 
\ref{fig:Mass_Depence_Diff_e}
we allow for larger fermion masses compared to $E_0$
and plot the difference of the Majorana magic and the Dirac magic, 
defined by
$\Delta \equiv M_\text{tot}^{\text{Maj}} - M_\text{tot}^{\text{Dir}}$.
In App.~\ref{app:Magic_Fermion_Masses} we 
also show the individual result for Dirac and Majorana neutrinos separately.

We display results for both considered bases, the magic in the helicity basis
and the non-local magic. From the figures it becomes apparent that the
choice of basis leads indeed to different outcomes. In particular,
for the case of electron neutrinos, the non-local magic for Majorana
neutrinos is almost everywhere larger while about for two third of
the shown region for the helicity basis the result is the other way around.
But since, the non-local magic minimizes the magic we consider this to
be the more robust (but less intuitive) basis.

Near our benchmark point with $m_\nu = 0.1$~eV and $m_e = 511$~keV  in all considered
scenarios Dirac neutrinos have less magic than the Majorana case.
This is due to the fact that small neutrino masses suppress the magic
in the Dirac case. But we also see that large neutrino masses
can change the story which would be interesting to study in extensions
of the SM with heavy neutrinos. But as mentioned before, we are motivated
by the time in cosmic history when neutrinos decoupled from the thermal
bath where heavy neutrinos are not expected to play an important role.

We also checked that for muon and tau annihilation we get qualitatively
the same results as long as neutrino masses remain small. Dirac neutrino
production has much less magic than Majorana neutrino production.

\section{Summary and Conclusions}
\label{sec:Summary}

We have calculated the magic associated to electron-positron
annihilation into neutrinos (electron and muon flavor) where
we neglected neutrino mixing. It turns out that the production
of Majorana neutrinos involves more magic which can be traced back
to the fact that the final-state wavefunction is anti-symmetrized
which is not the case for Dirac neutrinos. This difference is
present and even particularly transparent in the massless limit.
For realistic neutrino and electron masses that does not depend
on the chosen magic measure or basis of states.

Since these statements are based on some fundamental principles,
it is plausible that they extend to the full three-flavor neutrino
mixing scenario.
But to study this quantitatively we would have to consider a final-state which is far more complex
and we leave such a study for future work.

We have also seen that in a world where neutrinos would be much
heavier these statements would not hold and the production
of Dirac neutrinos could be associated with more magic. For which
masses this occurs exactly depends on the chosen basis and magic
measure though. Nevertheless, it would be interesting in the future to investigate
the high energy limit taking into account different neutrino mass mechanisms and ask
if there is a scenario where Majorana neutrinos would be associated
with less magic than Dirac neutrinos.

Nevertheless, our study gives a strong indication that in the early
universe, when neutrinos decoupled from the thermal bath, Dirac neutrinos
would have been the less computationally intensive choice. It remains
an open question though if Nature wants to minimize computational 
complexity or not. Independently, we think it is a peculiar observation
that Majorana neutrinos would lead to a far more complex wavefunction
of the Universe despite them having less degrees of freedom than
Dirac neutrinos.

\section*{Acknowledgments}

Hieu The Pham and Martin Spinrath are supported by the National Science and Technology Council
(NSTC) of Taiwan under
Grant Nos.\ NSTC 114-2112-M-007-030 and NSTC 115-2112-M-007-028.

\appendix

\section{Stabilizer States for Two-Qubit System}
\label{app:stabilizerstate}

For the convenience of the reader we provide here the full list of the
60 stabilizer states of a two-qubit system in our basis which is the same 
as in \cite{Li:2026zum} where we also take this coefficients from. We write a state
$\ket{\psi}$ using the basis
\begin{align}
    \label{eq:Stabilizer_Basis}
     \ket{\psi}= a_1\ket{\uparrow\uparrow}+a_2\ket{\uparrow\downarrow}+a_3\ket{\downarrow\uparrow}+a_4\ket{\downarrow\downarrow} \;.
\end{align}
In Tab.~\ref{tab:stabilizerstate} we list all 60 combinations of the
$a_i$ coefficients, where we ignore for the sake of readability normalization
factors. The first 36 states are the product of two single-qubit states, and the
24 latter states are two maximally entangled qubits.

\begin{table}
	\centering
	\begin{tabular}{c*{15}{c}}
    	\toprule
    	State \# & $1$ & $2$ & $3$ & $4$ & $5$ & $6$ & $7$ & $8$ & $9$ & $10$ & $11$ & $12$ & $13$ & $14$ & $15$ \\ \midrule
    	$a_1$ & $1$ & $0$ & $0$ & $0$ & $1$ & $1$ & $1$ & $1$ & $1$ & $1$ & $1$ & $1$ & $1$ & $1$ & $1$ \\ 
    	$a_2$ & $0$ & $0$ & $1$ & $0$ & $1$ & $-1$ & $-1$ & $1$ & $\ci$ & $-\ci$ & $-\ci$ & $\ci$ & $\ci$ & $-1$ & $-\ci$ \\ 
    	$a_3$ & $0$ & $0$ & $0$ & $1$ & $1$ & $-1$ & $1$ & $-1$ & $\ci$ & $-\ci$ & $\ci$ & $-\ci$ & $1$ & $\ci$ & $-1$ \\ 
    	$a_4$ & $0$ & $1$ & $0$ & $0$ & $1$ & $1$ & $-1$ & $-1$ & $-1$ & $-1$ & $1$ & $1$ & $\ci$ & $-\ci$ & $\ci$ \\
        \bottomrule\\

        \toprule
    	State \# & $16$ & $17$ & $18$ & $19$ & $20$ & $21$ & $22$ & $23$ & $24$ & $25$ & $26$ & $27$ & $28$ & $29$ & $30$ \\ \midrule
    	$a_1$ & $1$ & $1$ & $1$ & $1$ & $1$ & $1$ & $0$ & $0$ & $1$ & $1$ & $0$ & $0$ & $1$ & $1$ & $0$ \\ 
    	$a_2$ & $1$ & $-\ci$ & $-1$ & $\ci$ & $1$ & $-\ci$ & $1$ & $0$ & $0$ & $\ci$ & $1$ & $0$ & $0$ & $1$ & $1$ \\ 
    	$a_3$ & $-\ci$ & $1$ & $-\ci$ & $-1$ & $\ci$ & $0$ & $0$ & $1$ & $\ci$ & $0$ & $0$ & $1$ & $-\ci$ & $0$ & $0$ \\ 
    	$a_4$ & $-\ci$ & $-\ci$ & $\ci$ & $-\ci$ & $\ci$ & $0$ & $-\ci$ & $\ci$ & $0$ & $0$ & $\ci$ & $-\ci$ & $0$ & $0$ & $1$ \\ 
        \bottomrule\\

        \toprule
    	State \# & $31$ & $32$ & $33$ & $34$ & $35$ & $36$ & $37$ & $38$ & $39$ & $40$ & $41$ & $42$ & $43$ & $44$ & $45$ \\ \midrule
    	$a_1$ & $0$ & $1$ & $1$ & $0$ & $0$ & $1$ & $1$ & $1$ & $1$ & $1$ & $0$ & $0$ & $0$ & $0$ & $1$ \\ 
    	$a_2$ & $0$ & $0$ & $-1$ & $1$ & $0$ & $0$ & $0$ & $0$ & $0$ & $0$ & $1$ & $1$ & $1$ & $1$ & $-1$ \\ 
    	$a_3$ & $1$ & $-1$ & $0$ & $0$ & $1$ & $1$ & $0$ & $0$ & $0$ & $0$ & $1$ & $-1$ & $\ci$ & $-\ci$ & $-1$ \\ 
    	$a_4$ & $-1$ & $0$ & $0$ & $-1$ & $1$ & $0$ & $1$ & $-1$ & $\ci$ & $-\ci$ & $0$ & $0$ & $0$ & $0$ & $-1$ \\ 
        \bottomrule\\

        \toprule
    	State \# & $46$ & $47$ & $48$ & $49$ & $50$ & $51$ & $52$ & $53$ & $54$ & $55$ & $56$ & $57$ & $58$ & $59$ & $60$ \\ \midrule
    	$a_1$ & $1$ & $1$ & $1$ & $1$ & $1$ & $1$ & $1$ & $1$ & $1$ & $1$ & $1$ & $1$ & $1$ & $1$ & $1$ \\
    	$a_2$ & $-1$ & $1$ & $1$ & $-\ci$ & $\ci$ & $-1$ & $-\ci$ & $-1$ & $\ci$ & $-\ci$ & $\ci$ & $1$ & $1$ & $\ci$ & $-\ci$ \\
    	$a_3$ & $1$ & $-1$ & $1$ & $-\ci$ & $\ci$ & $-\ci$ & $-1$ & $\ci$ & $-1$ & $1$ & $1$ & $-\ci$ & $\ci$ & $\ci$ & $-\ci$ \\
    	$a_4$ & $1$ & $1$ & $-1$ & $1$ & $1$ & $-\ci$ & $-\ci$ & $\ci$ & $\ci$ & $\ci$ & $-\ci$ & $\ci$ & $-\ci$ & $-1$ & $-1$ \\ 
        \bottomrule
    \end{tabular}
	\caption{
        Here we provide a complete list for the 60 stabilizer states of 
        $\sigma_2$ of a two-qubit system. The coefficients are defined in eq.~\eqref{eq:Stabilizer_Basis} and in this table we provide their numerical
        values up to an overall unphysical phase and a possible normalization factor of $1$, $1/\sqrt{2}$ or $1/2$. The results in this table are taken from~\cite{Liu:2025qfl}.
    }
    \label{tab:stabilizerstate}
\end{table}

\section{Dependence of the Quantum Magic Measures on Fermion Masses}
\label{app:Magic_Fermion_Masses}

\begin{figure}
    \centering
    \includegraphics[width=0.96\linewidth]{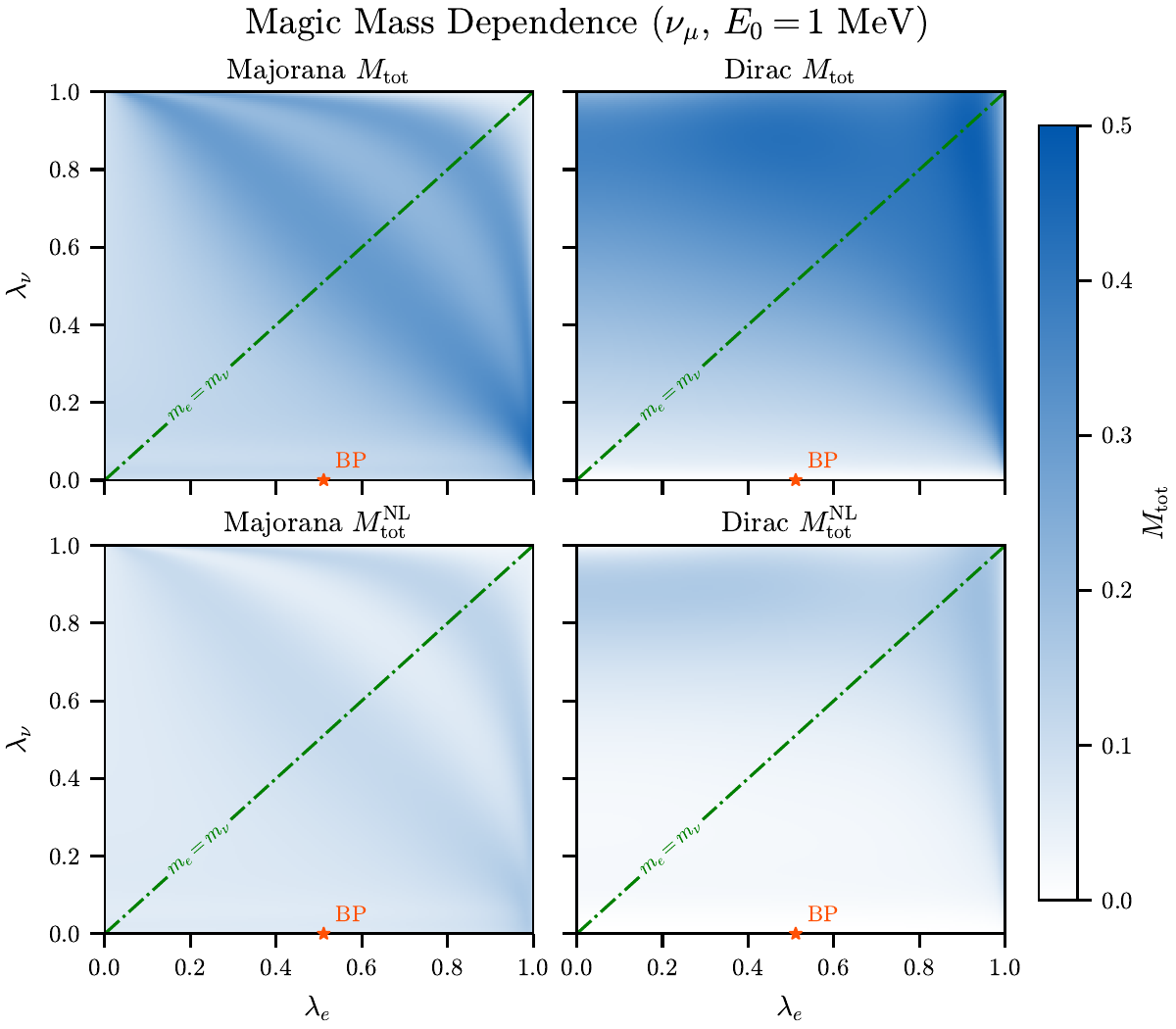} 
    \caption{
    The dependence of the magic measures for final state muon neutrinos
    on the fermion masses. We neglect mixing here such that $\lambda_\nu$
    corresponds to the ratio of the muon neutrino mass over $E_0 = 1$~MeV.
    In the upper row we show the magic in the helicity basis and in the
    lower row the non-local magic. On the (left) right we show the result
    for (Majorana) Dirac neutrinos. We highlight our benchmark point (BP)
    $m_\nu = 0.1$~eV, $m_e = 511$~keV with an orange star.
    }
    \label{fig:Mass_Depence_mu}
\end{figure}

\begin{figure}
    \centering
    \includegraphics[width=0.96\linewidth]{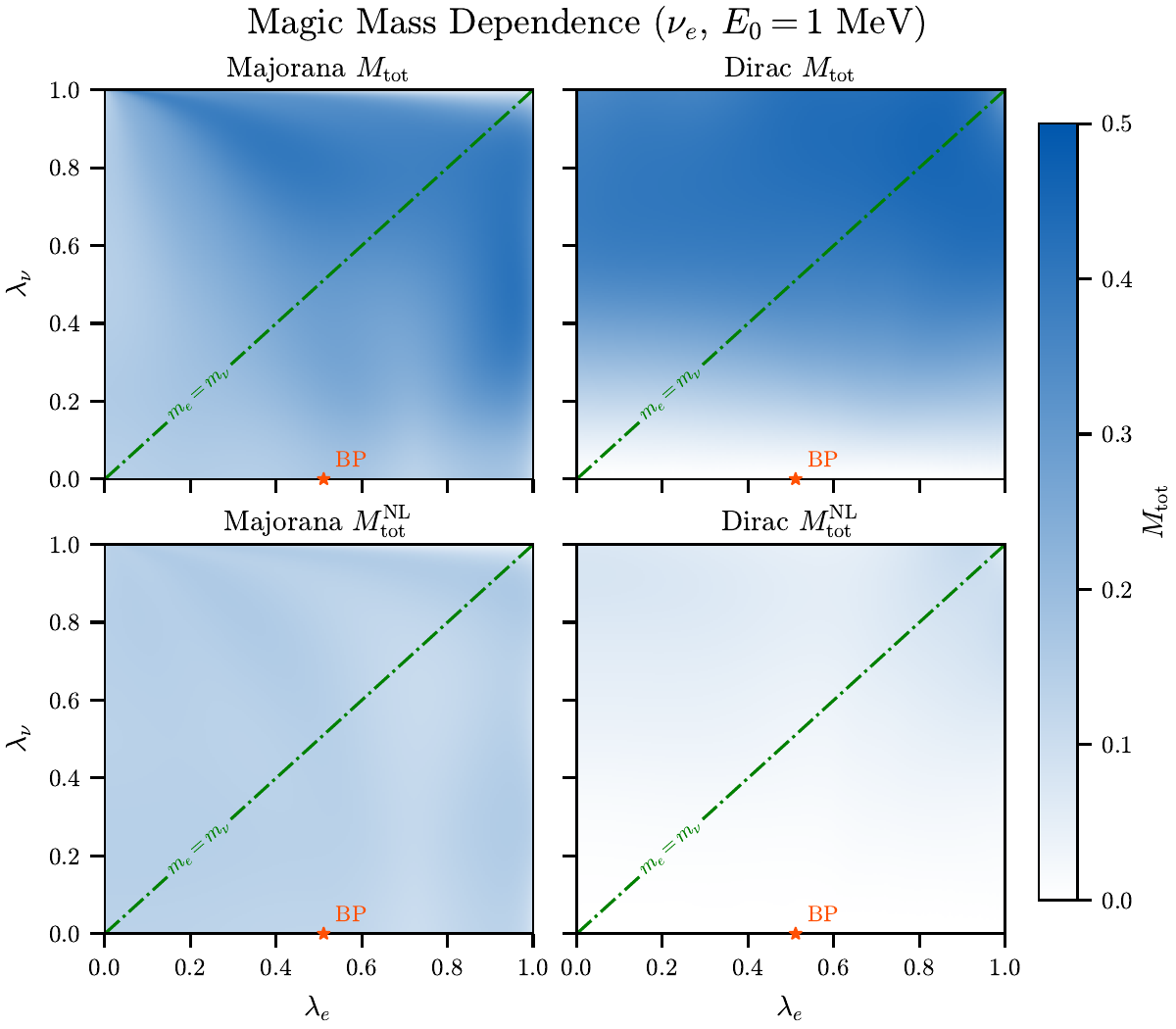} 
    \caption{
    The dependence of the magic measures for final state electron neutrinos
    on the fermion masses. We neglect mixing here such that $\lambda_\nu$
    corresponds to the ratio of the electron neutrino mass over $E_0 = 1$~MeV.
    In the upper row we show the magic in the helicity basis and in the
    lower row the non-local magic. On the (left) right we show the result
    for (Majorana) Dirac neutrinos. We highlight our benchmark point (BP)
    $m_\nu = 0.1$~eV, $m_e = 511$~keV with an orange star.
    }
    \label{fig:Mass_Depence_e}
\end{figure}

In this appendix we show the dependence of the magic in the
helicity basis and the non-local magic individually for the case
of Dirac and Majorana neutrinos. In Fig.~\ref{fig:Mass_Depence_mu}
we show the case of muon neutrinos in the final state (that means
without $W$-exchange contribution) and in Fig.~\ref{fig:Mass_Depence_e}
we show the case for electron neutrinos in the final state (that means
including $W$-exchange contribution).

In all plots there is a trend that towards larger masses, that means
larger $\lambda_\nu$ and $\lambda_e$ the magic becomes larger. Furthermore
near our benchmark point the production of Majorana neutrinos
always involve more magic than for the Dirac case.

\bibliographystyle{JHEP}
\bibliography{refs_v1}

\end{document}